\pdfoutput=1
\def\withpreprintnotice{1}
\documentclass[journal]{IEEEtran}
\usepackage{cite}
\usepackage{url}
\usepackage{amsmath,amssymb}
\usepackage{graphicx}
\usepackage{textcomp}
\usepackage{xcolor}
\usepackage{booktabs}
\usepackage{multirow}
\usepackage{tikz}
\usetikzlibrary{positioning,arrows.meta,fit}

\begin{document}

\title{BitVLA on an Edge FPGA: Ternary Vision-Language-Action Inference End to End}

\author{Sangram~Rout\\[1pt]
{\normalsize Independent Researcher\\
\texttt{sangramrout2021@u.northwestern.edu}}%
\ifdefined\withpreprintnotice\thanks{This work has been submitted to the IEEE for possible publication. Copyright may be
transferred without notice, after which this version may no longer be accessible.}\fi}

\maketitle

\begin{abstract}
Vision-language-action (VLA) models turn camera images and an instruction into robot actions, and are usually served
on GPUs. Ternary (1.58-bit) weights make edge FPGAs a plausible target. We run BitVLA, a 2.82-billion-parameter
ternary VLA, end to end on an AMD Kria KV260 board. Four fabric engines stream the ternary matrices from DDR, and an
integer attention unit of our own serves both the language model and the vision encoder. The method rests on three
rules. Every build must return its baseline's output bytes on the board. Every change of arithmetic becomes a new
baseline, tied through a PC model and a GPU emulator to closed-loop task success. Every board run is preceded by a
frozen prediction of its speed. One 8-action chunk takes 15.24\,s and 96\,J (module power), 51$\times$ faster than
the board's CPU cores alone, and the deployed arithmetic solves 488 of 500 LIBERO-Spatial episodes in emulation,
against the float reference's 483. To our knowledge this is the first ternary VLA run end to end on an FPGA.
\end{abstract}


\section{Introduction}
Robot control needs a new action at 10\,Hz or more. A desktop GPU computes one 8-action chunk of BitVLA in 0.68\,s in
our measurements, but VLA models carry billions of parameters, and hardware work on them is recent. A 16-chip 55\,nm
module runs a whole VLA with 6.7\,ms latency~\cite{vlsi26vla}. FPGA designs accelerate the flow-matching action expert
of $\pi_0$~\cite{tcas26pi0}, or a diffusion action head on a Kria KR260 while the vision model stays on a
GPU~\cite{edgedae}; a bit-serial 7\,nm design for such action heads is evaluated in simulation~\cite{geens26}. SmolVLA
runs end to end on an AMD laptop NPU in BF16, with the action head on the CPU~\cite{fccm26smolvla,smolvla}. On the
KV260, ternary language models already run with fabric engines~\cite{tellme,bitnetkv260}, BitNet 2B4T runs end to end
on a datacenter FPGA card with high-bandwidth memory~\cite{pensa}, and low-cost FPGAs are argued as edge products for
LLMs~\cite{hummingbirdplus}. Software runtimes serve VLAs on CPUs and embedded GPUs, BitVLA
included~\cite{vlacpp,robotcpp}.

BitVLA~\cite{bitvla} makes every layer ternary, the vision encoder included, so the whole model fits a 4\,GB board
that costs about 300 dollars. Running it there is a problem of method as much as of hardware. Each optimisation can
change the arithmetic without notice. Floating-point attention gives different low-order bits on a GPU, a CPU and a
fabric pipeline. And a closed-loop robot benchmark needs more than a day of board time, too long to repeat for every
change. Our contributions:
\begin{itemize}
\item A mapping of a whole ternary VLA onto the KV260, decided by how each class of work moves its bytes
(Section~\ref{sec:map}).
\item A fabric attention unit of our own for both towers. Its integer arithmetic is the same bit for bit in a C
model, a GPU emulator and the fabric, so its task success is measured once and holds for every implementation
(Section~\ref{sec:att}).
\item A verification method: byte identity on the board, a chain from the board's bytes to closed-loop task success,
planted bugs that test the checks themselves, and predictions frozen before each run (Section~\ref{sec:ver}).
\end{itemize}

\section{Workload and mapping}
\label{sec:map}
BitVLA combines a ternary SigLIP~\cite{siglip} vision encoder (26 layers), the ternary BitNet b1.58 2B4T language
model~\cite{bitnet2b4t,bitnet158} (30 layers), a bf16 projector and an MLP action head. One forward pass over 512
image tokens and 636 language-model positions yields a chunk of 8 actions; there is no decoding loop. We use the
authors' LIBERO-Spatial checkpoint unchanged. Its ternary weights pack into 499\,MB, five weights a byte, and the
packed values equal BitVLA's own rounding of the master weights exactly.

\begin{figure}[t]
\centering
\begin{tikzpicture}[font=\scriptsize, node distance=2.5mm and 3mm,
  st/.style={draw, rounded corners=2pt, align=center, inner sep=2pt, minimum height=9mm},
  arr/.style={-{Latex[length=1.4mm]}}]
\node[st] (in) {image\\+ text};
\node[st, right=of in] (vit) {SigLIP ViT\\26 layers};
\node[st, right=of vit] (pr) {projector\\bf16};
\node[st, right=of pr] (lm) {2B4T LM\\30 layers};
\node[st, right=of lm] (hd) {head\\8 actions};
\draw[arr] (in)--(vit); \draw[arr] (vit)--(pr); \draw[arr] (pr)--(lm); \draw[arr] (lm)--(hd);
\node[st, fill=gray!10, text width=11mm, anchor=north west] (ddr) at ([yshift=-6mm]in.south west) {DDR\\499\,MB\\ternary};
\node[st, fill=blue!8, text width=31mm, right=3mm of ddr] (fab) {fabric: 4 ternary engines\\(all ternary matrices),\\1 attention unit\\(both attentions)};
\node[st, fill=orange!10, text width=26mm, right=3mm of fab] (cpu) {4$\times$ Cortex-A53:\\projector, norms, RoPE,\\GELU, head, glue};
\draw[arr] (ddr)--(fab);
\draw[{Latex[length=1.4mm]}-{Latex[length=1.4mm]}] (fab)--(cpu);
\end{tikzpicture}
\caption{BitVLA on the KV260 (final build): the ternary matrices and both attentions run on the fabric, everything
else on the A53 cores.}
\label{fig:map}
\end{figure}
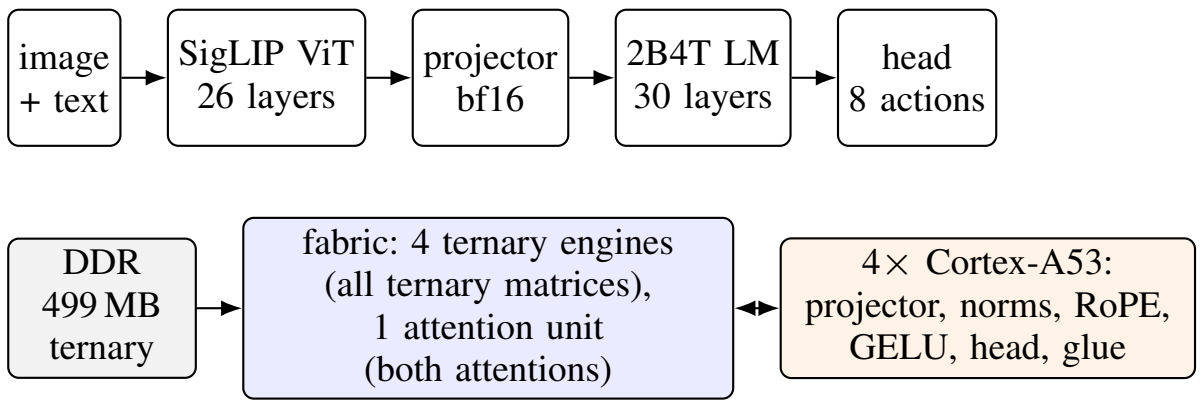

Table~\ref{tab:work} lists the work per class and Fig.~\ref{fig:map} the mapping. We place each class by how it moves
its bytes.

\emph{Ternary matrices} are 95\% of the multiply-adds, and their weights cannot be held on the chip. They stream from
DDR through four engines adapted from the open-source bitnet-kv260 design~\cite{bitnetkv260}, at 250\,MHz. An engine
reads 80 weights at a time and applies them in three slices over two cycles, so one weight read serves 6 token
positions and the four engines perform 960 ternary multiply-adds a cycle. The language model's weights are
therefore streamed 106 times a chunk instead of 636. Both towers together stream 51\,GB a chunk at 7.8\,GB/s,
against the 12.1\,GB/s that the DDR path delivers (measured), so the engines are bound by compute, not by memory.

\emph{Attention} is 4\% of the multiply-adds but took 57\% of the chunk on the CPU cores (build H in
Table~\ref{tab:work}). Its operands are activations, small enough to hold on the chip, so it gets a unit of its own
(Section~\ref{sec:att}).

\emph{Element-wise work} (norms, RoPE, GELU, residuals) moves many bytes per operation and stays in a C runtime on
the four Cortex-A53 cores, with the bf16 projector and the action head. So that the cores do not idle while the
engines stream, the runtime prepares one batch of 6 positions while the engines work on another.

The final bitstream uses 79,421 LUTs (67.8\%), 97\% of the block RAM and 98\% of the URAM, and meets timing at
250\,MHz with +0.016\,ns of slack.

\begin{table}[t]
\caption{Work in one 8-action chunk and where the time goes (seconds, measured, medians of 3 runs). H: attention
in software. N: final build. $^{F}$: on the fabric; other times on the A53 cores}
\label{tab:work}
\centering
\footnotesize
\setlength{\tabcolsep}{4pt}
\begin{tabular}{@{}lrrr@{}}
\toprule
Class & Multiply-adds & H & N\\
\midrule
Ternary matrices, language model & 1.325\,T & \multirow{2}{*}{10.29$^{F}$} & \multirow{2}{*}{4.11$^{F\ddagger}$}\\
Ternary matrices, vision encoder & 0.203\,T & & \\
Attention, language model & 62.1\,G & 22.15 & 1.84$^{F\dagger}$\\
Attention, vision encoder & 7.9\,G & 3.32 & 0.92$^{F\dagger}$\\
Projector (bf16) & 4.9\,G & 2.11 & 2.21\\
Norms, GELU, glue, rest & -- & 6.80 & 6.17\\
\midrule
Chunk & 1.603\,T & 44.67 & 15.24\\
\bottomrule
\multicolumn{4}{@{}p{0.95\columnwidth}@{}}{$^{\dagger}$includes the A53 cores' query rounding and division.
$^{\ddagger}$time the cores wait for the engines; the engines stream weights for 6.7\,s, and the cores work during
the rest of it.}
\end{tabular}
\end{table}

\section{An integer attention unit}
\label{sec:att}
Attention is where an FPGA port most easily drifts from its reference: the softmax is usually computed in floating
point, and its result depends on the order of the sums. We fix one integer arithmetic instead, that of the
decode-attention units in bitnet-kv260~\cite{bitnetkv260}, and implement it three times: in a C model, in a GPU
emulator and in a fabric unit of our own. Queries, keys and values are rounded to int8 with 16-bit scales $\alpha$ (per head for a query; per token
and head group for keys and values). For a query $q$ and the keys $k_j$ and values $v_j$ of one head,
\begin{align*}
s_j &= \operatorname{clamp}_{24}\!\big((q\!\cdot\!k_j)\,\alpha_q\alpha_{k_j} \gg 24\big), & m &= \max_j s_j,\\
w_j &= E(m-s_j), & W &= \textstyle\sum_j w_j,\\
U &= \textstyle\sum_j \big((w_j\,\alpha_{v_j}) \gg 16\big)\,v_j, & o &= U/W,
\end{align*}
where $E$ is a 20-bit exponential read from two tables and $U$ is kept in 40 bits. The maximum is exact because it is found
in a first pass, before any exponent is taken; a second pass forms the sums. Every step is an integer operation of a
stated width, so the result does not depend on the platform or on the order of evaluation. Only the final division
runs on the host, in double precision.

\begin{figure}[t]
\centering
\begin{tikzpicture}[font=\scriptsize, node distance=4mm and 4mm,
  st/.style={draw, rounded corners=2pt, align=center, inner sep=2pt, minimum height=8mm, minimum width=22mm},
  arr/.style={-{Latex[length=1.4mm]}}]
\node[st, fill=gray!10] (k) {keys\\streamed once};
\node[st, fill=blue!8, right=of k] (p1) {phase 1: $q\!\cdot\!k_j$\\for 4 queries};
\node[st, fill=blue!8, right=of p1] (sc) {scores $s_j$,\\maxima $m$};
\node[st, fill=blue!8, below=of k] (v) {values $v_j$\\on chip};
\node[st, fill=blue!8, below=of p1] (p2) {phase 2: $E(m-s_j)$,\\sums $W$, $U$};
\node[st, fill=orange!10, below=of sc] (h) {host:\\$o=U/W$};
\draw[arr] (k)--(p1); \draw[arr] (p1)--(sc); \draw[arr] (v)--(p2); \draw[arr] (p2)--(h);
\draw[arr] (sc.south west)--(p2.north east);
\end{tikzpicture}
\caption{The attention unit. Blue: on the fabric. The maximum is found in phase 1, so phase 2 needs no
renormalisation.}
\label{fig:unit}
\end{figure}
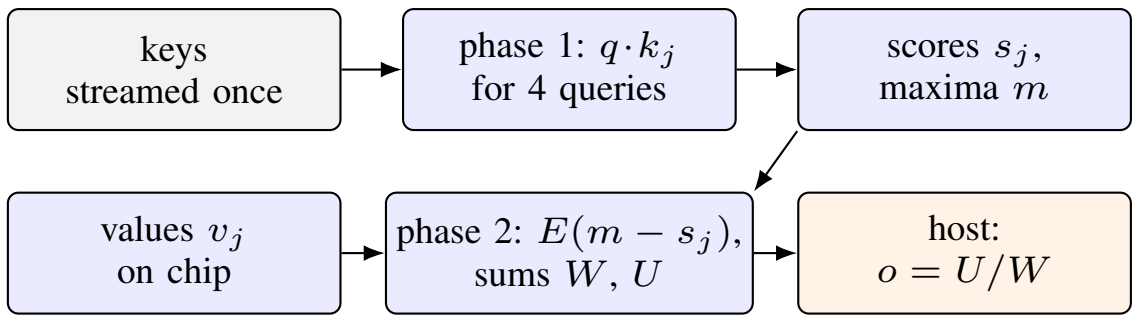

Fig.~\ref{fig:unit} shows the unit, written in Vitis HLS and run at 200\,MHz. It keeps four queries, their scores and
one layer's values on the chip. In phase 1 the keys stream past once for the four queries, and the scores and row
maxima are stored. In phase 2 the values come from the on-chip store and the 40-bit sums sit in the DSP blocks' own
accumulators. Holding a block of queries on the
chip while the keys stream once follows TeLLMe's prefill attention~\cite{tellme}; the arithmetic stays that of the
bitnet-kv260 units, bit for bit. One unit
serves both towers: the language model (20 heads of width 128) and the vision encoder (16 heads of width 72, padded
to 80).

An earlier build (I) ran the language model's attention on two of those decode-attention units, already present in
the BitNet bitstream. They take one query at a time and re-read every key in both passes, 31.8\,GB a chunk, which bounds them by their
input stream. Our unit reads each key once per four queries.

The int8 rounding changes the model's outputs (0.4--0.8\% relative error a layer), so moving attention into this
arithmetic is not a byte-preserving step. It is a new baseline, and Section~\ref{sec:ver} gives what a new baseline
must pass.

\begin{table*}[t]
\caption{Builds on the board, grouped by stage (measured; medians of 3 runs after a warm-up, CPU-only rows 2 runs and
1 run). One chunk-time prediction was frozen before each build's run}
\label{tab:ladder}
\centering
\footnotesize
\setlength{\tabcolsep}{4pt}
\begin{tabular}{@{}lllrrl@{}}
\toprule
Build & Change & Outputs & Chunk & Speed-up & Frozen predictions\\
\midrule
A & first working runtime; attention on the A53 cores & reference & 139.57\,s & 1.00$\times$ & 56\,s: miss\\
B--H$^{\dagger}$ & six runtime steps (threads, NEON, portable maths) & two new baselines; board = PC & 44.67\,s & 3.12$\times$ & 3 of 6 in (H: 41--49\,s)\\
I & LM attention on two reused fabric units (int8) & new baseline; board = PC & 30.48\,s & 4.58$\times$ & 26.5--31\,s: in\\
J--L & our attention unit, for both towers & new baseline; board = PC & 21.45\,s & 6.51$\times$ & 3 of 3 in\\
M & 6 tokens a weight read (third engine slice) & = L & 19.31\,s & 7.23$\times$ & 17.3--19.5\,s: in$^{\ast}$\\
N & A53 work overlaps the engine calls & = L & 15.24\,s & 9.16$\times$ & 15.6--18.2\,s: miss (faster)\\
\midrule
\multicolumn{6}{@{}l}{\emph{No fabric: the same board's four A53 cores only}}\\
CPU, ours & build H's code, ternary matrices in software & = H & 770.7\,s & 0.18$\times$ & 200--700\,s: miss\\
CPU, robot.cpp & the authors' engine~\cite{robotcpp}, scalar path & within GPU bound & 3,572.9\,s & 0.04$\times$ & 3,000--5,400\,s: in\\
\bottomrule
\multicolumn{6}{@{}l}{$^{\ast}$second attempt; the first missed its range. $^{\dagger}$six builds; the letter G was not used.}
\end{tabular}
\end{table*}

\begin{table}[t]
\caption{LIBERO-Spatial, 500 episodes (measured, GPU emulation of the board's arithmetic)}
\label{tab:libero}
\centering
\footnotesize
\begin{tabular}{@{}lrl@{}}
\toprule
Arithmetic & Solved & Wilson 95\%\\
\midrule
GPU float reference & 483 (96.6\%) & 94.6--97.9\%\\
Board, float attention (build H) & 487 (97.4\%) & 95.6--98.5\%\\
\quad integer attention, LM only (I) & 482 (96.4\%) & 94.4--97.7\%\\
\quad integer attention, both towers (K--N) & 488 (97.6\%) & 95.9--98.6\%\\
Broken model (control) & 9 of 100 & \\
\bottomrule
\end{tabular}
\end{table}

\begin{table}[t]
\caption{Against SmolVLA on an AMD XDNA1 NPU~\cite{fccm26smolvla} (our task evidence is emulated; one multiply-add counts as two operations)}
\label{tab:smol}
\centering
\footnotesize
\begin{tabular}{@{}lrr@{}}
\toprule
 & SmolVLA, NPU & BitVLA, KV260\\
\midrule
Parameters & 0.45\,B, BF16 & 2.82\,B, ternary\\
Work a call (G operations) & 250 & 3,206\\
Time a call & 5.0\,s & 15.24\,s\\
Against the same chip's CPU & 19$\times$ slower & 17--51$\times$ faster\\
Hardware price (USD) & 600--900 (mini PC) & about 300\\
Energy a call & not reported & 96\,J\\
Task evidence & 1 PushT episode & 500 episodes\\
\bottomrule
\end{tabular}
\end{table}

\section{Verification method}
\label{sec:ver}
\begin{figure}[t]
\centering
\begin{tikzpicture}[font=\scriptsize, node distance=4mm and 9mm,
  box/.style={draw, rounded corners=2pt, align=center, inner sep=2pt, minimum height=7mm, minimum width=17mm},
  arr/.style={-{Latex[length=1.5mm]}}, lab/.style={midway, above, align=center, inner sep=1pt}]
\node[box] (board) {KV260 board\\15.24\,s a chunk};
\node[box, right=of board] (pc) {PC model\\(same C code)};
\node[box, right=of pc] (emu) {GPU emulator\\(board integers)};
\node[box, below=5mm of emu] (lib) {LIBERO, 500 ep.\\488 solved};
\node[box, below=5mm of board] (ref) {GPU float\\reference};
\node[box, below=5mm of pc] (lib2) {LIBERO, 500 ep.\\483 solved};
\draw[<->] (board) -- node[lab]{equal\\bytes} (pc);
\draw[<->] (pc) -- node[lab]{layer\\match} (emu);
\draw[arr] (emu) -- (lib);
\draw[arr] (ref) -- (lib2);
\end{tikzpicture}
\caption{Verification chain. Task success uses the board's arithmetic emulated on a GPU, not the board in the loop.}
\label{fig:chain}
\end{figure}
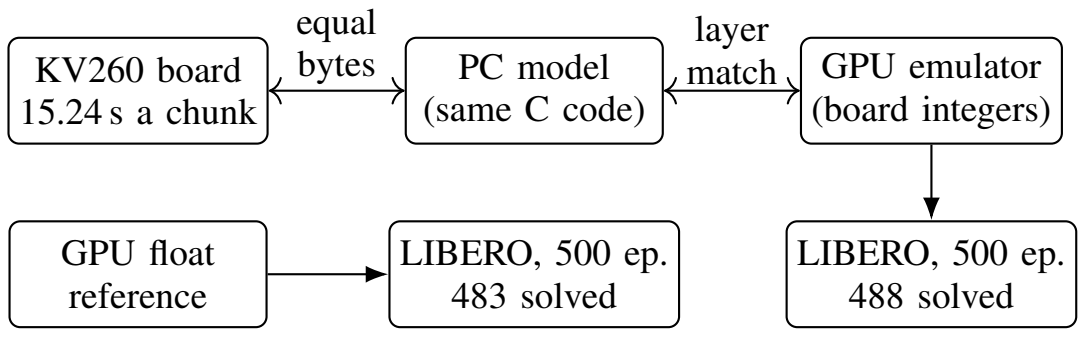

A faster build is useless if it no longer drives the robot. Fig.~\ref{fig:chain} shows how each build is tied to task
success.

\emph{Board equals PC model.} The runtime is compiled without automatic fusing of multiply-adds; the fused ones it
uses are explicit NEON instructions. Its \texttt{exp}, \texttt{tanh} and \texttt{erf} are our own routines, equal to
glibc's double-precision results rounded once to float on all $2^{32}$ inputs. A PC build of the same code therefore
returns the board's bytes, and all 13 stage tensors of a chunk are compared on every run.

\emph{Two kinds of step.} A step either leaves every output byte unchanged, which is checked on the board against
the previous build, or it changes the arithmetic on purpose and becomes a new baseline. There were four: portable
maths (build D), fused multiply-adds (F), and integer attention in the language model (I) and in the vision encoder
(K). A new baseline must equal its PC model byte for byte. Builds D, F and I were also held within bounds, frozen
beforehand, against the GPU float reference, and each new attention arithmetic (I, K) had to pass a 500-episode run
under a rule frozen before the run.

\emph{PC model to task.} A GPU emulator runs BitVLA's graph with the board's integer arithmetic in all 366 ternary
layers and with the attention arithmetic of Section~\ref{sec:att}, at 0.3\,s a chunk. On a calibration frame it
matches the C model layer by layer to within the 1-ulp noise floor (62 of 62 checks). On a whole layer the fabric
unit returns the C model's bytes (0 of 1.63\,M values differ), and the emulator's attention equals them bit for bit.
The emulator, not the board, runs the closed-loop
LIBERO-Spatial benchmark~\cite{libero}.

\emph{Testing the checks.} We planted 12 bugs in the runtime: byte identity caught all 12, whereas numerical bounds
against the GPU caught 9. The emulator's layer check caught 5 of 5 planted bugs (causal mask, key/value swap, norm
epsilon, GELU variant, action slots). Before synthesis, the attention unit's source caught 19 of 19 planted
arithmetic errors in C simulation. A deliberately broken model solves 9 of 100 episodes, so the benchmark detects
failure.

\emph{Frozen predictions.} Before each board run we write the expected chunk time, as a range, to a time-stamped
file. A miss is recorded, not tuned away. Of the 13 builds, 8 landed inside their range (Table~\ref{tab:ladder}). The
first prediction missed by 2.5$\times$ (56\,s against 138\,s measured): attention on the A53 cores, not the ternary
matrices, dominated the chunk. That miss set the order of the work that followed.

\section{Results}
\label{sec:res}
\textbf{Speed.} Table~\ref{tab:ladder} gives the builds. Runtime work on the A53 cores takes the chunk from 139.57 to
44.67\,s. With the engines replaced by software, the same code returns the same bytes in 770.7\,s, so the fabric
makes build H 17.3$\times$ faster than the board's own cores. Moving attention onto the fabric then cuts
language-model attention from 22.15 to 1.84\,s (Table~\ref{tab:work}), and the third engine slice and the overlap
bring the chunk to 15.24\,s. In that build the cores wait 4.1\,s for the engines; the projector and the element-wise
work, 8.4\,s, are now the largest part.

\textbf{Energy.} The board's INA260 sensor on the module's 5\,V feed (module power, not wall power) reads 6.3\,W
during a chunk of the final build: 96\,J a chunk, 12\,J an action, against 260\,J for build H. The module idles at
about 4.3\,W with the bitstream loaded, so about two thirds of a chunk's energy is idle draw, and energy follows time.

\textbf{Task success.} Table~\ref{tab:libero} gives LIBERO-Spatial on 500 episodes. With both attentions in the
unit's arithmetic the emulator solves 488 (frozen pass rule: at least 473). Against the float reference it wins 10
episodes and loses 5 (McNemar $p=0.30$); none of the three deployed arithmetics differs detectably from the
reference.

\textbf{Against other platforms.} Table~\ref{tab:smol} sets the result beside the closest published deployment,
SmolVLA on a laptop NPU. The two hosts and workloads differ, so this does not rank the accelerators. A desktop beats
our board: on a desktop PC the authors' CPU engine takes 2.7\,s for one cold prediction with 16
threads~\cite{robotcpp}, 5.6$\times$ faster than the board, and the GPU reference 0.68\,s.

\section{Discussion and limitations}
\textbf{Next blocks.} The bf16 projector still runs on the A53 cores. Moving it to the attention unit's idle DSP
blocks would bring the chunk to about 13\,s (estimated); it changes the arithmetic, so it needs its own task-success
run. The block RAM and URAM are nearly full, so further blocks need room first, for example one shared activation
store for the four engines instead of four copies. \textbf{Bandwidth.} At 12.1\,GB/s the weight stream alone sets a
floor of 4.2\,s a chunk at 6 tokens a weight read. Going below it needs more tokens per read and more activation
storage, or weights that do not stream from DDR at all. \textbf{Limits.} 15.24\,s a chunk is far from 10\,Hz control,
although planning may run slower than the control loop~\cite{corki}, which a chunked VLA already exploits. Task
success is measured on the emulator; the board is verified on single observations byte for byte, not yet with the
board in the control loop. On four held-out frames the frozen layer rule failed in 1--5 vision layers (traced to its
one-sample noise estimate; the revised rule is not yet frozen). Background processes on the board add 1--3\,s to some
chunks; we report medians of runs in one session. One suite, LIBERO-Spatial, is tested.

\section{Conclusion}
A whole ternary VLA runs on a 300-dollar FPGA board. One integer attention arithmetic, shared by a C model, a GPU
emulator and a fabric unit, and a rule that every build either returns the same bytes or re-earns its task success,
let us cut a chunk from 139.57 to 15.24\,s while the deployed arithmetic keeps the reference's task success. The
projector and the element-wise work are the next fabric blocks.

\section*{Acknowledgment}
AI use: an AI assistant (Claude, Anthropic) was used to write and optimise the runtime code, to run and analyse the
experiments, and to draft the text, tables and figures of this paper. All reported numbers were checked against
logged measurements.

\end{document}